\documentclass[final,3p,twocolumn]{elsarticle}

\makeatletter
\def\ps@pprintTitle{%
  \let\@oddhead\@empty
  \let\@evenhead\@empty
  \let\@oddfoot\@empty
  \let\@evenfoot\@oddfoot
}
\makeatother

\usepackage[pagewise]{lineno}
\modulolinenumbers[1]
\usepackage{hyperref}
\usepackage{svg}
\hypersetup{colorlinks=true,pdfborder=0 0 0}
\usepackage{subcaption}
\usepackage{amsmath,bm,siunitx,amssymb,caption,booktabs}
\usepackage{ulem}
\usepackage{comment}
\usepackage{xspace}

\usepackage{capt-of}

\usepackage{textcomp,gensymb}
\usepackage{cleveref}
\usepackage{xcolor}
\usepackage{placeins}

\journal{arxiv}

\begin{document}

\begin{frontmatter}

\title{Rank-optimal, spectrally controlled implicit neural representations of EBSD enable indexing-free subgrain analysis }

\address[az-mse]{Department of Materials Science and Engineering, University of Arizona, Tucson, AZ 85721, USA}
\address[az-am]{Graduate Interdisciplinary Program in Applied Mathematics, University of Arizona, Tucson, AZ 85721, USA}

\author[az-mse]{I-Tzu Huang}
\author[az-mse,az-am]{Marat I. Latypov\corref{cor1}}
\cortext[cor1]{corresponding author}
\ead{latmarat@arizona.edu}

\begin{abstract}

Tensor-factorized implicit neural representations (TF-INR) of electron backscatter diffraction (EBSD) scans were recently introduced to provide continuous, differentiable descriptions of diffraction patterns, enabling microstructural analysis beyond the discrete measurement grid. The original representations relied on manual selection of the factorization rank, were prone to spurious high-frequency fluctuations in their diffraction-gradient fields, and allowed only qualitative analysis of these fields. Here, we introduce a procedure based on principal component analysis (PCA) that determines the optimal rank before neural training and incorporate spectral control to suppress spurious fluctuations in the learned diffraction-gradient field. We further demonstrate how hierarchical watershed segmentation of the gradient field yields quantitative microstructural information. Applied to an interstitial-free steel, 
the framework resolves individual subgrain regions and enables their size to be measured directly from the diffraction-gradient field. The continuous representation also preserves grain boundary positions under severe undersampling: with only $1\%$ of the original measurement positions, TF-INR  achieves a mean offset of $1.88$ pixels relative to the reference grain boundary positions, compared with $3.61$ and $3.05$ pixels for bilinear and bicubic PCA interpolation, respectively. This work thereby establishes a direct, indexing-free, and automated route from EBSD measurements to quantitative analysis of grain and subgrain structures.

\end{abstract}
\end{frontmatter}

\section{Introduction}

Electron backscatter diffraction (EBSD) is widely used to map the microstructure of crystalline materials, including their grain orientations, grain boundaries, and local deformation \cite{adams1993orientation,wright2011review}. In an EBSD scan, a diffraction pattern is recorded at each position as the electron beam moves across the sample surface. These electron backscatter diffraction patterns (EBSPs) contain Kikuchi bands, which encode local lattice information for further analysis \cite{dingley1992microtexture,wilkinson1997electron,schwartz2009electron}. Conventional EBSD analysis is restricted to the discrete scan points at which patterns are acquired \cite{schwartz2009electron}. Consequently, orientation maps and subsequent microstructural analyses are limited by the scan step size, which may lead to artifacts, such as staircase boundaries \cite{bachmann2011grain,wright2011review,huang2026neural}.

Implicit neural representations (INRs) offer a route beyond the discrete measurement grid by expressing a signal as a continuous function of its coordinates using a coordinate-based neural network \cite{sitzmann2020implicit}. Recently, we demonstrated pattern-level neural representations of EBSD scans \cite{huang2026neural}, in which the diffraction patterns of a scan are described as a continuous function of the specimen coordinates instead of a set of discrete measurements. High-fidelity representation of Kikuchi patterns in an EBSD scan was achieved with a tensor-factorized INR (TF-INR) by factorizing the diffraction intensity, $I$, over specimen $(x,y)$ and detector $(u,v)$ coordinates:
\begin{equation}
\hat{I}(x,y,u,v) = \sum_{r=1}^{R} A_r(x,y)B_r(u,v)
\label{eq:tfinr}
\end{equation}
\noindent where $\mathbf{A}(x,y)$ are continuous specimen-domain coefficient fields weighting $R$ detector-domain basis patterns, $\mathbf{B}(u,v)$. The coefficient fields are captured by a sinusoidal representation network (SIREN) \cite{sitzmann2020implicit}, while all elements of the discrete basis patterns are learnable.

This representation enables reconstruction of full EBSPs at specimen positions not limited to the measurement grid as well as microstructure analysis through automatic differentiation. The first capability allows pattern-level super-resolution in the specimen frame \cite{huang2026neural}, which is attractive for recovering diffraction information between sparsely sampled scan positions. The second capability leverages the differentiability of the learned representation. The coefficient field, $\mathbf{A}(x,y)$, is infinitely differentiable with respect to $x,y$ because it is represented by a neural network with $\sin$ activation functions so that its spatial gradients can be computed directly through automatic differentiation. The magnitude of the gradient of the coefficient field is defined as:
\begin{equation}
S(x,y) = \|\nabla \mathbf{A}(x,y)\|_{\mathrm{F}},
\label{eq:gradient}
\end{equation}
\noindent where $\|\cdot\|_{\mathrm{F}}$ denotes the Frobenius norm.
The gradient magnitude (referred to hereafter as the {\it{diffraction-gradient field}}) localizes changes in the diffraction field that are likely to correspond to grain boundaries and microstructure heterogeneities within grains. The diffraction-gradient field thus has the potential to serve as an efficient and indexing-free route to detecting grain boundaries and intragranular heterogeneities.

Despite these capabilities, three limitations hinder the practical use of TF-INR for quantitative microstructure analysis. First, TF-INR requires selecting the factorization rank, $R$, which is a key parameter that controls the fidelity of the representation and the training cost. While prior work used {\it{some}} guidance from principal component analysis (PCA) in terms of captured variance~\cite{huang2026neural}, an objective procedure for determining an appropriate rank for each individual EBSD scan has yet to be established. An efficient procedure is important because screening candidate ranks through repeated training is computationally expensive.

Second, gradient-based analysis can be sensitive to high-frequency oscillations that may arise in sinusoidal networks~\cite{novello2025tuning}. Although these fluctuations may be difficult to recognize in reconstructed EBSPs, they can become pronounced upon differentiation, introducing artifacts into the diffraction-gradient field~\cite{verma2025relevant,novello2025tuning}. 

Third, although the reported diffraction-gradient fields localize grain boundaries visually, they have not yet been used for quantitative microstructural analysis (e.g., grain size or chord-length distributions \cite{latypov2018application,whitman2025sr}) because it requires segmentation of the field. This limitation is particularly important for subgrains, which are separated by low-angle boundaries and provide key information about deformation substructure and its evolution during grain growth \cite{bennett2024dynamic}. Resolving and quantifying these weak boundaries can be challenging: prior EBSD studies have relied on specialized orientation processing followed by manual identification or separate software-based segmentation to extract subgrain structures \cite{bennett2024dynamic,bennett2024imaging}.

To address these limitations, this study establishes a unified framework that integrates efficient scan-specific rank selection, spectrally controlled TF-INR, and watershed segmentation. The rank is determined before neural training from the reconstruction error of PCA at held-out scan positions, which avoids repeated and costly trial trainings. Spectral initialization and frequency bounding, as developed in TUNER \cite{novello2025tuning}, are incorporated into the SIREN to suppress spurious components while preserving the spatial variations associated with crystallographic boundaries. The resulting diffraction-gradient field is then used directly for automated subgrain segmentation and quantification. Watershed segmentation partitions the gradient field into basins separated by watershed lines \cite{vincent1991watersheds}, whereas hierarchical P-watershed segmentation \cite{PAlgorithm} avoids the oversegmentation produced by the classical algorithm. We test this framework on a published dataset of interstitial-free (IF) steel \cite{bennett_iv_2024_11403783,bennett2024dynamic,bennett2024imaging}. This material has rich substructure and can thus test what the gradient field can expose at the subgrain scale. For this dataset, a spectrally controlled TF-INR model trained at the selected rank yields a clean gradient field in which individual subgrain boundaries are resolved as closed contours. Segmentation of this field produces subgrain map and the subgrain size that agrees with a published analysis based on high-angular-resolution EBSD (HR-EBSD). We further compare TF-INR with PCA interpolation under sparse sampling and show that the continuous representation better preserves grain boundaries. These developments provide a single workflow from neural representation of EBSPs on a sparse grid to quantitative microstructural analysis without orientation indexing. 

The main contributions are:
\begin{enumerate}
\item An objective, scan-specific rank selection procedure based on PCA evaluation before neural training.
\item A spectrally controlled TF-INR that suppresses spurious spatial fluctuations while preserving diffraction-band features and producing a cleaner derivative field.
\item A watershed-based workflow for segmenting diffraction-gradient fields and measuring individual subgrain regions.
\item An indexing-free route from EBSPs to subgrain statistics, evaluated against published HR-EBSD measurements.
\item A comparison with PCA interpolation under sparse sampling, showing that TF-INR better preserves orientations near grain boundaries and grain boundary positions.
\end{enumerate}

\begin{figure*}[t]
\centering
\includegraphics[width=\textwidth]{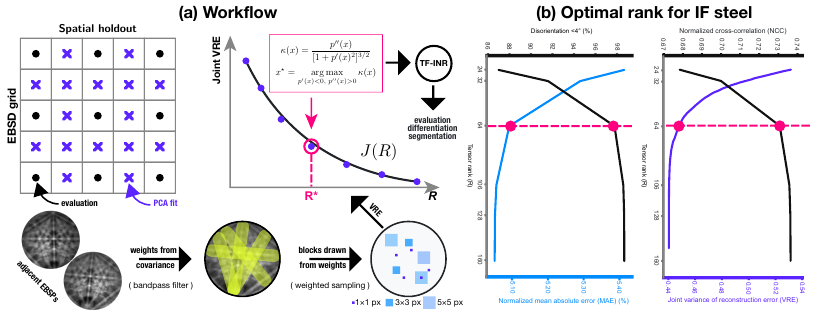}
\caption{Pictorial overview of (a) the proposed procedure of optimal rank $R$ determination and (b) its application to IF steel shown in terms of joint CV-VRE, NCC, MAE, and fraction of pixels with orientation deviation below $4^\circ$. The obtained $R^\star=64$ corresponds to the onset of the fidelity plateau.}
\label{fig:fig1}
\end{figure*}

\section{A new TF-INR framework for EBSD}

The proposed framework takes the EBSPs of a scan as input and consists of three steps, described in the following subsections. First, the factorization rank $R^\star$ of TF-INR is selected for the given scan using PCA alone, before any neural training (Section~\ref{sec:rank_selection}). Second, a TF-INR with spectral control of its specimen-domain network is trained at the selected rank, yielding a continuous representation of the scan whose diffraction-gradient field, $S(x,y)$, is free from spurious fluctuations (Section~\ref{sec:spectral}). Third, $S(x,y)$ is partitioned by hierarchical watershed segmentation, and the size of the resulting regions is measured (Section~\ref{sec:segmentation}). The full mathematical details of rank selection and segmentation are given in Section~\ref{app:supp_methods}.

\subsection{Efficient rank selection}
\label{sec:rank_selection}

The key idea of the proposed selection is identifying the rank using the variance of reconstruction error (VRE) obtained for EBSPs reconstructed by PCA at held-out EBSD scan positions. This selection is based entirely on PCA, which avoids computationally expensive trial TF-INR trainings. Our approach also focuses on selected ``blocks'' in EBSPs for both computational efficiency and emphasis on diffraction-bearing detector regions instead of the low-information background.

\textbf{PCA and reconstruction error.}
We work with masked, normalized, and mean-centered EBSPs, $\mathbf{x}_n\in\mathbb{R}^{d}$, containing $d$ detector pixels. EBSD scan positions are divided by a checkerboard-like partition into a PCA-fitting set $\mathcal{T}$ and a held-out set $\mathcal{H}$. The checkerboard-like partition spatially interleaves fitting and held-out positions throughout the scan, allowing reconstruction error to be evaluated at positions not used for PCA fitting. All rank-selection criteria are evaluated on $\mathcal{H}$, while PCA on $\mathcal{T}$ determines $k=R-1$ principal components, $\mathbf{V}_k$, and their scores, $\mathbf{z}_n^{(k)}=\mathbf{V}_k^T\mathbf{x}_n$.

To assess how well $k$ principal components describe the diffraction signal, we extend the reconstruction formulation of Qin and Dunia \cite{qin2000determining} from single variables to detector blocks and compute the block reconstruction error

\begin{equation}
\begin{aligned}
\widehat{\mathbf{f}}_{n,b}^{(k)}
&=
\left[
\mathbf{I}_{q}
-
\mathbf{P}_{b,k}\mathbf{P}_{b,k}^{T}
+
\epsilon\mathbf{I}_{q}
\right]^{-1}
\\
&\quad\times
\left(
\mathbf{x}_{n,b}
-
\mathbf{P}_{b,k}\mathbf{z}_n^{(k)}
\right),
\end{aligned}
\label{eq:block_reconstruction}
\end{equation}
where $\mathbf{x}_{n,b}$ are square blocks of intensity from the full EBSPs ($\mathbf{x}_n$) containing $q=s^2$ pixels, $\mathbf{I}_q$ is the $q\times q$ identity matrix and $\epsilon=10^{-8}$ stabilizes near-singular block inversions, and $\mathbf{P}_{b,k}$ are the corresponding blocks in the principal components, $\mathbf{V}_k$. Thus, $\widehat{\mathbf{f}}_{n,b}^{(k)}$ measures how well the information in block $b$ can be reconstructed from the $k$-dimensional diffraction subspace.

We use small blocks at three scales, $s\in\{1,3,5\}$, to capture diffraction information over multiple local detector neighborhoods and reduce sensitivity to any single block size. To examine whether the selected rank depends on this choice, we repeated the same analysis with an expanded set of seven scales, $s\in\{1,3,5,7,9,11,15\}$. The three-scale formulation selected $R=64$, while the seven-scale formulation selected $R=70$, showing that extending the detector neighborhood did not significantly change the selected rank or the onset of the VRE plateau. The three smaller scales are therefore sufficient for identifying the onset of saturation and are retained in the multiscale formulation. This choice also keeps the blockwise computation compact: since each $s\times s$ block contains $q=s^2$ pixels, the corresponding dense linear solve involves a $q\times q$ matrix and scales nominally as $\mathcal{O}(q^3)=\mathcal{O}(s^6)$. For the steel dataset considered here, the complete rank-selection procedure required 2.56~min, whereas a single TF-INR training at $R=64$ required 2.22~h for the original TF-INR and 3.09~h for the spectrally controlled TF-INR (Section~\ref{sec:spectral}). 

\textbf{Diffraction-weighted multiscale VRE.}
EBSPs contain Kikuchi bands and background \cite{winkelmann2007many}. To focus the analysis on the diffraction signal, we use the covariance between neighboring band-pass-filtered patterns to identify detector regions that vary consistently across the scan. Detector regions with larger covariance are sampled with higher probability and receive proportionally larger weight in the reconstruction-error variance.

For each block scale $s\in\{1,3,5\}$, the held-out cross-validated variance of reconstruction error (CV-VRE) is calculated from the weighted variance of the block reconstruction error normalized by the corresponding variance of the measured intensities. The geometric mean across the three scales defines the rank-selection objective, the joint CV-VRE $\mathcal{J}(R)$ (details in Section~\ref{app:multiscale_vre}).

\textbf{Marginal-knee selection.} The minimum of $\mathcal{J}(R)$ may lie on a broad plateau where increasing rank gives little further improvement (see the joint CV-VRE curve in Fig.~\ref{fig:fig1}b). We therefore seek the onset of this plateau instead of the absolute minimum ($R_{\mathrm{abs}}$). To this end, for a range of $R\leq R_{\mathrm{abs}}$, $\ln R$ and $\mathcal{J}(R)$ are normalized and fitted with a low-order polynomial, whose order is selected using the Bayesian information criterion. The optimal rank, $R^\star$, is then taken at the maximum positive curvature of the decreasing branch, which gives the smallest rank near the onset of saturation (Fig.~\ref{fig:fig1}a). Section~\ref{app:knee} contains further details.

\subsection{Spectrally controlled TF-INR}
\label{sec:spectral}

The TF-INR formulation described in Eq.~\eqref{eq:tfinr} provides a continuous representation of EBSD patterns through the learned coefficient fields, \(\mathbf{A}(x,y)\). Spatial differentiation gives greater weight to higher spatial frequencies, so even small-amplitude oscillations in the learned coefficient fields can become prominent in their gradients~\cite{verma2025relevant}. To suppress such artifacts, we incorporate the spectral initialization and adaptive frequency bounding of TUNER \cite{novello2025tuning} into the SIREN network.

\textbf{Architecture and initialization}. The TF-INR architecture follows our prior work \cite{huang2026neural}, with a specimen-domain SIREN consisting of five sinusoidal layers of width 512. The first and hidden layers use frequency parameters of $\omega_0^{(1)}=30$ and $\omega_0^{(h)}=30$, respectively. The network outputs $R-1$ learned coefficients, with the first coefficient fixed at $A_1=1$. The factorization rank was set to $R^\star$ determined by the procedure in Section~\ref{sec:rank_selection}. The detector bases were initialized using the mean diffraction pattern and the leading $R^\star-1$ principal components obtained from up to $2\times10^5$ training patterns.

\textbf{Spectral control.} Similar to TUNER work \cite{novello2025tuning}, the first-layer weights were initialized from integer spatial frequencies bounded by the Nyquist limit of the sampled specimen grid. In our implementation, 70\% of the frequencies were sampled from a low frequency range covering one quarter of the maximum frequency, while the remainder were sampled from the full admissible range. The first-layer frequencies were then fixed during training. The subsequent sinusoidal layers used bounded effective weights:
\begin{equation}
    \tanh(\mathbf{W}_\ell)\operatorname{diag}(\mathbf{c}_\ell);
    \qquad
    \mathbf{c}_\ell=2\sigma(\boldsymbol{\eta}_\ell),
\end{equation}
where $\mathbf{c}_\ell$ contains learnable bounds and $\sigma$ denotes the sigmoid function. The bounds were initialized to 1.0 and 0.6 for low- and high-frequency inputs of the first hidden layer, respectively, and to $\sqrt{6/512}$ for subsequent layers. Their mean was regularized during training to constrain the generation of higher-frequency components.

\begin{figure}[t]
  \centering
  \includegraphics[width=\columnwidth]{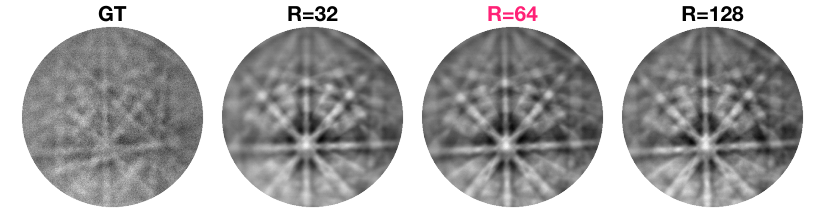}
  \caption{EBSP reconstructions at different ranks. The joint CV-VRE criterion selects $R^\star=64$. Below this rank, the Kikuchi bands remain blurred, while little visual change occurs at larger ranks. Additionally, the TF-INR reconstructions suppress pattern noise while retaining the band structure.}
  \label{fig:fig2}
\end{figure}

\textbf{Frequency-range selection.} The input frequency range was selected using pilot training runs of $10^4$ optimization steps. Starting from the sampling-grid Nyquist limit, the allowable frequency range was progressively reduced by a factor of $\sqrt{2}$. Candidate models were evaluated by mean squared reconstruction error at spatially interleaved positions withheld from pilot training. The frequency range yielding the lowest error was recorded and used for the subsequent training process.

\textbf{Training.} The main training parameters followed the original TF-INR \cite{huang2026neural,huang2026tfinrgithub}, using Adam with an initial learning rate of $10^{-4}$ and batches of 32,768 sampled specimen-detector coordinates, weights of 2 for diffraction-band pixels and 1 elsewhere, and basis regularization of $\lambda_B=10^{-6}$. An additional penalty of $10^{-2}$ times the normalized intensity variance and the mean learned frequency bound was applied. Training proceeded for up to $2\times10^5$ cumulative optimization steps, with monitoring every 1000 steps and early stopping after 30 evaluations without an improvement greater than $10^{-5}$. The learning rate was halved after 10 evaluations without sufficient improvement, down to a minimum of $10^{-6}$.

\subsection{Segmentation of the diffraction-gradient field}
\label{sec:segmentation}

To enable quantitative microstructure analysis using the $S(x,y)$ field, we first developed a segmentation procedure based on conventional watershed segmentation \cite{vincent1991watersheds}. Its preliminary tests, however, resulted in oversegmentation for microstructure. To address this issue, we implemented the hierarchical P-watershed algorithm \cite{PAlgorithm}. The P-algorithm extends conventional waterfall watershed segmentation by allowing contours removed at intermediate hierarchical levels to be reintroduced according to their initial contour altitude. 

The $S$ field is first normalized using the 1st and 99.5th percentiles, clipped to $[0,1]$, and subsequently Gaussian-smoothed ($\sigma=0.74$ pixels) to suppress small local fluctuations before watershed segmentation. Regional minima are identified as the initial basins, and watershed lines separating adjacent basins define the initial set of contours. Each contour retains the gradient level associated with the watershed topography, allowing its persistence to be evaluated during hierarchical simplification. At each hierarchical level, the P-algorithm \cite{PAlgorithm} progressively merges neighboring basins and re-evaluates their separating contours. Unlike the standard waterfall transform, a contour removed at one level is not discarded permanently; it can be reintroduced at a later level when its original contrast remains sufficient relative to the surrounding hierarchy. The generalized P reintroduction criterion allows a contour $C$ to reappear when $\lambda a_0(C)>h_{i+1}(C)$, where $a_0(C)$ denotes its initial altitude, $h_{i+1}(C)$ its altitude in the hierarchical image at level $i+1$, and $\lambda$ is a tunable parameter \cite{PAlgorithm}. Here, we use $\lambda=7.6$. This reintroduction prevents the premature removal of boundaries during hierarchical simplification. The process continues until the hierarchy converges. Both parameters, $\sigma$ and $\lambda$, were manually tuned using the subgrain size reported for this material \cite{bennett2024dynamic} as a reference. 

Since contours may disappear and reappear during the P hierarchy, successive boundary sets are not necessarily nested. We therefore obtain the final boundary set from the intersection of contour supports across all hierarchical levels, retaining only boundaries that persist throughout the hierarchy. The resulting boundaries partition the $S(x,y)$ field into segmented regions, and boundary pixels are assigned to the nearest region to obtain a complete segmentation map.

\begin{figure*}[t]
  \centering
  \includegraphics[width=\textwidth]{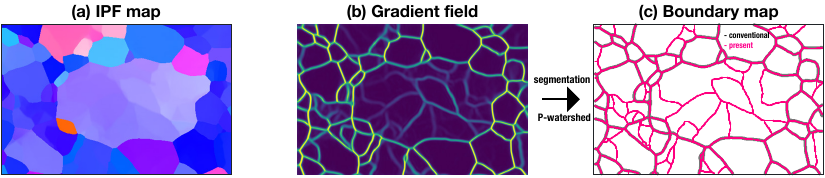}
  \caption{Subgrain segmentation of an IF steel microstructure comparing (a) the IPF-Z map with (b) the diffraction-gradient field $S(x,y)$ of the rank-optimal, spectrally controlled TF-INR and (c) its P-watershed segmentation. The resulting subgrain size, $\ell=18.93~\mu\mathrm{m}$, is consistent with the  value of $19.4\pm0.9~\mu\mathrm{m}$ obtained with the HR-EBSD workflow \cite{bennett2024dynamic}, against which the two segmentation parameters were tuned.}
  \label{fig:fig3}
\end{figure*}

\section[Dataset and evaluation]{Dataset and evaluation}

We used a publicly available EBSD dataset acquired by Bennett and Taleff from a titanium-added IF steel \cite{bennett_iv_2024_11403783}. The steel sheet, received in the hard as-rolled condition, was deformed in tension along the rolling direction at $850^\circ$C and a constant true-strain rate of $10^{-4}~\mathrm{s}^{-1}$ to a true strain of 0.225. The specimen was then air-quenched to preserve the subgrains formed during high-temperature deformation \cite{bennett2024dynamic,bennett2024imaging}. The resulting microstructure contains numerous subgrains with some boundaries too weakly misoriented to be resolved by conventional Hough-indexed EBSD \cite{bennett2024imaging}. The EBSPs were acquired 
at an accelerating voltage of 20~kV, a working distance of 20~mm, and a specimen tilt of $70^\circ$. The scan comprises $520\times340$ positions on a square grid with a step size of $0.5~\mu\mathrm{m}$, covering $260\times170~\mu\mathrm{m}^2$, and a full-resolution pattern of $446\times446$ pixels ($1\times1$ binning) was stored at each position \cite{bennett_iv_2024_11403783}.

Upon rank selection as outlined in Section~\ref{sec:rank_selection}, we trained spectrally controlled TF-INR instances at the selected and neighboring ranks for this dataset. The representation trained at the optimal $R^\star$ was compared with other INR instances trained at lower and higher $R$ values in terms of normalized cross-correlation (NCC), normalized mean absolute error (MAE) of raw intensity, and orientation deviation by indexing reconstructed patterns and comparing their orientations with reference orientations obtained from ground-truth measured EBSPs.

To test the effect of spectral control, the original TF-INR \cite{huang2026neural}, was also trained at the optimal rank $R^\star$. Reconstructed patterns and diffraction-gradient fields were compared to examine noise. To quantify pattern quality, we evaluated the measured EBSPs and reconstructions from both TF-INR models using the image quality metric $Q$ proposed by Krieger Lassen \cite{lassen1994ebsd}, as implemented in kikuchipy \cite{aanes2026kikuchipy}. The metric was calculated on the same central detector region using both raw patterns and patterns processed with Gaussian Fourier-domain bandpass filtering, following the procedure described earlier \cite{huang2026neural}. The filter parameters, $\sigma_{\mathrm{low}}=0.25$ and $\sigma_{\mathrm{high}}=0.035$, were adopted from Thome et al. \cite{thome2019ni}.

The diffraction-gradient field from the rank-optimal, spectrally controlled TF-INR model was then segmented using the described P-watershed algorithm. The segmented microstructure was analyzed in terms of the average lineal-intercept subgrain size obtained from the mean area of the segmented regions not truncated by the scan border using the ASTM E112-13 relationship \cite{astm-e112}. This size was compared with that reported by Bennett and Taleff for the same material \cite{bennett2024dynamic}. In their analysis, the measured EBSPs were processed by high-angular-resolution EBSD (HR-EBSD), first by cross-correlation \cite{bennett2024dynamic} and later by high-precision spherical harmonic transform indexing \cite{bennett2024imaging}, to obtain orientation maps that resolve the small misorientations across subgrain boundaries. Subgrain boundaries were then delineated from these maps using misorientation thresholds, either manually or with a dedicated graph-based segmentation algorithm \cite{bennett2024imaging}, and the subgrain size was computed from the mean subgrain area using the same ASTM E112-13 relationship. We refer to this sequence (HR-EBSD orientation processing, misorientation-based boundary delineation, and size measurement) as the {\it{HR-EBSD workflow}}. We use the subgrain size obtained with its cross-correlation variant (i.e., $19.4\pm0.9~\mu\mathrm{m}$ \cite{bennett2024dynamic}) as the benchmark for our indexing-free analysis and as the reference for tuning the segmentation parameters (Section~\ref{sec:segmentation}). This value is the mean and standard deviation over specimens deformed to four true strains between 0.086 and 0.225, across which the subgrain size remained approximately constant \cite{bennett2024dynamic}. For the specimen analyzed here (true strain of 0.225), the later spherical-harmonic analysis reported smaller sizes of $16.3~\mu\mathrm{m}$ (manual) and $16.0~\mu\mathrm{m}$ (automatic) \cite{bennett2024imaging}, a difference that may reflect its finer misorientation resolution ($0.035^\circ$ compared with $0.075^\circ$ for cross-correlation) \cite{bennett2024imaging}.

\begin{figure*}[t]
  \centering
  \includegraphics[width=\textwidth]{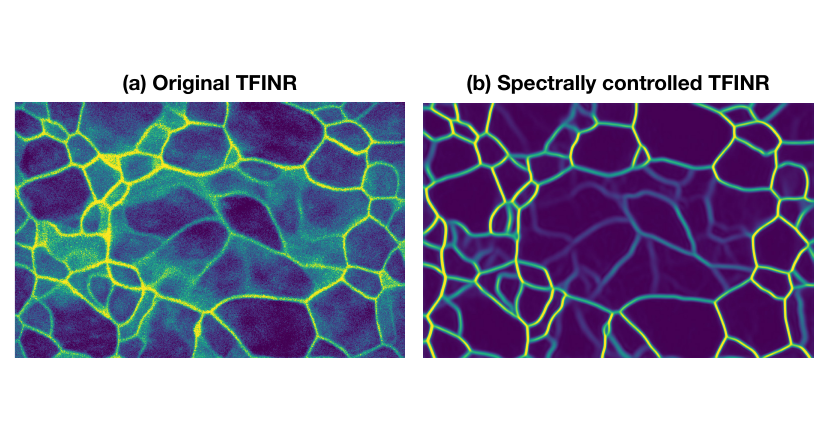}
  \caption{Comparison of diffraction-gradient fields obtained from (a) the original TF-INR and (b) the spectrally controlled TF-INR. Spectral control suppresses spurious high-frequency fluctuations within grain interiors while preserving distinct grain and subgrain boundaries, yielding a cleaner gradient field for subsequent microstructural analysis.}
  \label{fig:figS}
\end{figure*}

In addition, we compared the presented TF-INR approach with alternative PCA-based methods in terms of interpolation for pattern-level super-resolution. To this end, models were trained on subsampled scan grids at strides of 4, 8, and 10 and evaluated at positions excluded from training. PCA with bilinear and bicubic interpolation of spatial coefficients served as baselines. Orientation accuracy was evaluated by the fraction of reconstructed points with disorientation below $4^\circ$, reported as a function of distance from reference grain boundaries defined by a $5^\circ$ misorientation threshold. Grain boundary ridges extracted from the reconstructed diffraction-gradient fields were also compared with reference grain boundary positions identified by orientation-based segmentation to evaluate boundary precision based on their spatial offsets.

\section{Results}

\subsection{Rank selection and reconstruction fidelity}
\label{sec:res_rank}

\begin{figure*}[t]
  \centering
  \includegraphics[width=\textwidth]{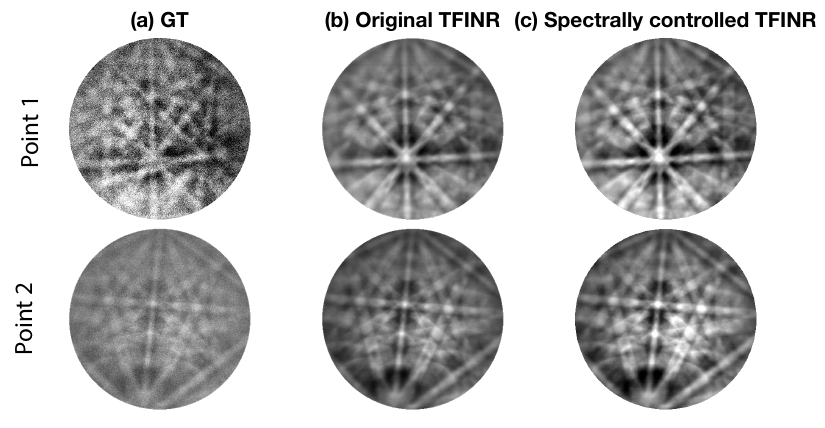}
  \caption{Comparison of measured and reconstructed EBSPs at two representative points. The columns show (a) the ground truth (GT) patterns, (b) reconstructions from the original TF-INR, and (c) reconstructions from the spectrally controlled TF-INR. Compared with the original TF-INR, the spectrally controlled model produces sharper and cleaner Kikuchi band structures through denoising.}
  \label{fig:ebsp_compare}
\end{figure*}

The presented rank selection procedure identifies the optimal rank $R^\star=64$ for the IF steel microstructure (Fig.~\ref{fig:fig1}b). TF-INR training across the candidate ranks confirms this selection: NCC and disorientation agreement rise rapidly and MAE falls up to the selected rank, with little change thereafter. Specifically, increasing $R$ from 64 to 160 improves NCC from 73.07\% to 73.64\%, reduces normalized MAE from 5.09\% to 5.05\%, and increases the fraction of disorientations below $4^\circ$ from 97.77\% to 98.68\%. All three metrics change by less than 1.0 percentage point with the increasing $R$ over this range. However, training time increases by 56\%, showing that the proposed pre-training rank selection achieves a favorable balance between reconstruction fidelity and computational cost. Notably, when $R=512$, all three metrics deteriorate, with the largest decrease in orientation accuracy. Relative to $R^\star=64$, the fraction of disorientations below $4^\circ$ drops from 97.77\% to 53.63\%, NCC decreases from 73.07\% to 52.12\%, and normalized MAE increases from 5.09\% to 6.22\%. These results demonstrate that, for this dataset and under the same training settings and early-stopping criteria, increasing the rank does not merely lead to performance saturation; an excessively high rank can significantly degrade model performance, showing the importance of identifying the optimal rank.

The effect of rank is seen more directly in the reconstructed EBSPs (Fig.~\ref{fig:fig2}). At $R=32<R^\star$, the Kikuchi bands remain blurred, whereas the $R^\star=64$ and $R=128$ reconstructions are nearly indistinguishable. The selected rank is approximately eight times lower than the rank fixed a priori previously \cite{huang2026neural} for a different material (IN718), while preserving the diffraction features needed for the downstream analysis. The degradation at $R=512$ observed for the IF steel scan shows that a suitable rank depends on the dataset.

\subsection[Effect of spectral control]{Effect of spectral control}

Spectral control suppresses the fluctuations within grain interiors while preserving distinct grain and subgrain boundaries in the diffraction-gradient field (Fig.~\ref{fig:figS}). The original TF-INR exhibits numerous fine-scale fluctuations within grain interiors. Although these fluctuations are subtle in the reconstructed patterns, spatial differentiation accentuates high-frequency variations in the learned coefficient fields~\cite{verma2025relevant}, making them more conspicuous in the resulting gradient field. With spectral control introduced, the TF-INR suppresses these unwanted fluctuations while preserving the sharp Kikuchi band structures. This can also be observed in the reconstructed EBSPs (Fig.~\ref{fig:ebsp_compare}). Compared with the original TF-INR, the EBSPs reconstructed by the spectrally controlled TF-INR show cleaner band structures.

\begin{figure*}[!t]
    \centering
    \includegraphics[width=0.85\textwidth]{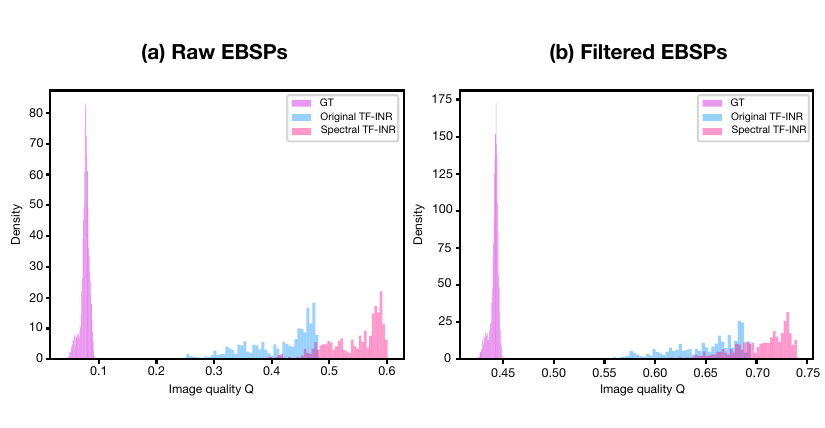}
    \caption{Distributions of image quality $Q$ for measured EBSPs (GT), original TF-INR reconstructions, and spectrally controlled TF-INR reconstructions. (a) Raw patterns and (b) patterns subjected to the same Gaussian bandpass filtering. Both TF-INR models exhibit higher image quality than the measured patterns, with spectral control providing a further improvement under both conditions.}
    \label{fig:iq_hist}
\end{figure*}

This denoising effect is quantitatively supported by the image quality distributions (Fig.~\ref{fig:iq_hist}). Even without additional filtering, both TF-INR reconstructions exhibit substantially higher image quality than the measured EBSPs, which indicates that learning a continuous representation of the diffraction field can suppress measurement noise while retaining the characteristic band structures. Spectral control further increases the mean image quality from $Q=0.4101$ to $0.5417$. After applying the same Gaussian bandpass filter to all patterns, the mean image quality remains higher for both the original and spectrally controlled TF-INR ($Q=0.6463$ and $0.7030$, respectively) than for the filtered measurements ($Q=0.4412$). These results demonstrate the potential of TF-INR for EBSP denoising and enhancement beyond conventional filtering. To this end, spectral control further improves the stability of the derivative field required for microstructural analysis.

\subsection{Indexing-free quantification of subgrain structure}
\label{sec:res_segmentation}

Beyond pattern reconstruction, the continuous TF-INR representation enables quantitative microstructural analysis through direct segmentation of the diffraction-gradient field $S(x,y)$. The field resolves both grain and subgrain boundaries (Fig.~\ref{fig:fig3}), allowing individual subgrain regions to be delineated using P-watershed segmentation. The resulting average lineal-intercept subgrain size, $\ell=18.93~\mu\mathrm{m}$, agrees with the reported value of $19.4\pm0.9~\mu\mathrm{m}$ obtained for the same material with the HR-EBSD workflow \cite{bennett2024dynamic}. It lies between this benchmark and the values of $16.0$ to $16.3~\mu\mathrm{m}$ reported for this specimen with spherical-harmonic HR-EBSD \cite{bennett2024imaging}. Since $\sigma$ and $\lambda$ were tuned with the benchmark as a reference (Section~\ref{sec:segmentation}), this agreement shows that segmentation of $S(x,y)$ can reproduce the size reported with misorientation-based methods. Once these two parameters are set, the segmentation is obtained directly from the learned diffraction-gradient field, without the orientation indexing, misorientation thresholding, or manual annotation required in the HR-EBSD workflow.

\subsection{Super-resolution near grain boundaries}

As reported earlier, TF-INR enables pattern-level super-resolution for EBSD datasets \cite{huang2026neural}. An alternative method for reconstructing sparsely sampled EBSD data is to represent EBSPs in a PCA basis and interpolate the resulting spatial coefficient fields~\cite{wilkinson2019applications}. To test whether TF-INR offers an advantage beyond PCA-based interpolation, we compared it with bilinear and bicubic interpolation of principal component coefficients. We focused the comparison on grain boundary regions where the diffraction field varies most rapidly. Reconstructed EBSPs at unmeasured scan positions were indexed and compared with orientations obtained from the measured patterns.  

\begin{figure*}[!t]
    \centering
    \includegraphics[width=0.85\textwidth]{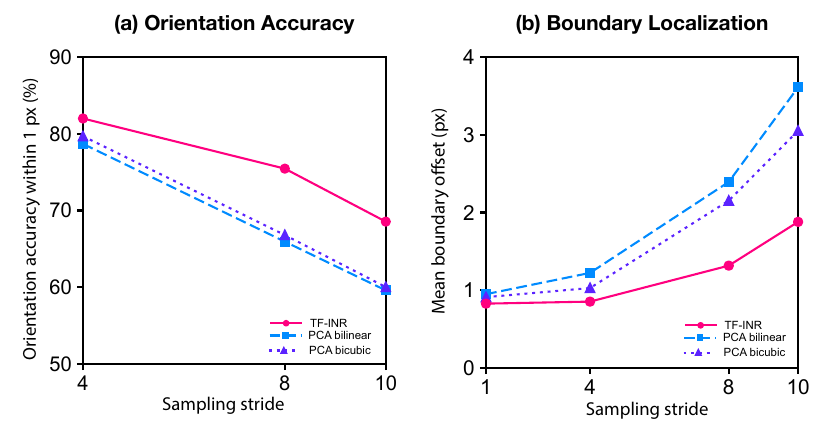}
    \caption{
    Comparison of TF-INR and PCA interpolation under sparse EBSD sampling.
    (a) Orientation accuracy within one pixel of reference grain boundaries, defined as the fraction of reconstructed orientations with disorientation below $4^\circ$.
    (b) Mean spatial offset between reference grain boundaries and ridges extracted from the reconstructed diffraction-gradient field $S(x,y)$.
    Reference grain boundaries are defined using a $5^\circ$ misorientation threshold.
    }
    \label{fig:gb_precision}
\end{figure*}

Within one pixel of a reference grain boundary (Fig.~\ref{fig:gb_precision}a), TF-INR achieved 82.00\% accuracy at stride 4, compared with 78.70\% and 79.70\% for bilinear and bicubic PCA; at stride 8, the gap widened to 75.46\% versus 65.94\% and 66.81\%. At stride 10, with only $1\%$ of the original measurement positions retained, TF-INR achieved $68.55\%$ orientation accuracy within one pixel of the reference boundaries, compared with $59.59\%$ and $60.02\%$ for bilinear and bicubic PCA, respectively. These differences correspond to $22\%$ and $21\%$ fewer points exceeding the $4^\circ$ disorientation threshold, respectively. The overall orientation accuracy remains $96.21\%$. The larger gap at sparser sampling demonstrates that TF-INR better preserves crystallographic transitions under sparse sampling than interpolation of PCA coefficients.

We further tested whether the reconstructed diffraction field preserved the boundary positions themselves. Grain boundary ridges extracted from the diffraction-gradient field ($S$) were compared with reference grain boundary positions obtained by orientation-based segmentation (Fig.~\ref{fig:gb_precision}b). At stride 4, the mean boundary offset of TF-INR was 0.85 pixels, essentially unchanged from 0.83 pixels at full sampling, while bilinear and bicubic PCA gave offsets of 1.22 and 1.03 pixels. With increasing stride, the separation widened. At stride 10, the mean offset increased to only 1.88 pixels for TF-INR, compared with 3.61 and 3.05 pixels for bilinear and bicubic PCA.

These results demonstrate that the continuous TF-INR representation better preserves the grain boundaries under sparse sampling, extending its advantage beyond orientation reconstruction to boundary-network fidelity.

\section{Conclusion}

We developed a procedure for objective rank selection for tensor-factorized neural representations of EBSD scans, a spectrally controlled variant that suppresses spurious fluctuations in their diffraction-gradient fields, and a framework for quantitative analysis of these fields. The rank-selection procedure relies entirely on pre-training PCA, identifying the onset of reconstruction-fidelity saturation without repeated neural training. For the IF steel studied here, the optimal rank was determined in 2.56~min, compared with 2.22~h for original TF-INR training and 3.09~h for the spectrally controlled TF-INR at the selected rank. 

The resulting representation provides more than high-fidelity pattern reconstruction. Spectral control improves diffraction-pattern image quality and suppresses spurious fluctuations in the learned gradient field. Under sparse sampling, TF-INR also yields a lower mean offset relative to the reference grain boundary positions than conventional PCA interpolation.

Hierarchical P-watershed segmentation converts the learned diffraction-gradient field into quantitative microstructural information without orientation indexing or manual boundary delineation. For IF steel, the resulting subgrain size of $18.93~\mu\mathrm{m}$ agrees with the reported $19.4\pm0.9~\mu\mathrm{m}$ obtained with the HR-EBSD workflow, against which the two segmentation parameters were calibrated. Together, these results establish a direct route from continuous diffraction-pattern representations to quantitative, indexing-free microstructural characterization, providing a basis for autonomous analysis of EBSD data.

\section[Methodological details]{Methodological details}
\label{app:supp_methods}

\subsection{Diffraction-weighted multiscale VRE}
\label{app:multiscale_vre}

This section provides the full details, definitions, and expressions for the diffraction-weighted multiscale variance of reconstruction error (VRE) used for pre-training rank selection.

Let $\mathbf{x}_n\in\mathbb{R}^{d}$ denote the masked, normalized, and mean-centered $n$th EBSP, where $n$ indexes scan positions and $d$ is the number of retained detector pixels. Scan positions are divided by a checkerboard-like partition into a PCA-fitting set $\mathcal{T}$ and a held-out set $\mathcal{H}$. PCA is fitted only on $\mathcal{T}$.

For candidate TF-INR rank $R$, we retain
\begin{equation}
k=R-1
\end{equation}
principal components,
\begin{equation}
\mathbf{V}_k=
[\mathbf{v}_1,\ldots,\mathbf{v}_k]
\in\mathbb{R}^{d\times k}
\end{equation}
because the mean diffraction pattern provides the first TF-INR basis. For a held-out EBSP $\mathbf{x}_n$, the PCA score vector is
\begin{equation}
\mathbf{z}_n^{(k)}
=
\mathbf{V}_k^T\mathbf{x}_n
\label{eq:supp_pca_score}
\end{equation}

For a detector block $b$ containing $q=s^2$ pixels, let
\begin{equation}
\mathbf{E}_b
=
[\mathbf{e}_{j_1},\ldots,\mathbf{e}_{j_q}]
\in\mathbb{R}^{d\times q}
\end{equation}
denote the corresponding pixel-selection matrix, where $\mathbf{e}_j$ is the $j$th canonical basis vector. We define
\begin{equation}
\mathbf{x}_{n,b}
=
\mathbf{E}_b^T\mathbf{x}_n;
\qquad
\mathbf{P}_{b,k}
=
\mathbf{E}_b^T\mathbf{V}_k
\label{eq:supp_block_defs}
\end{equation}

Extending the reconstruction formulation of Qin and Dunia \cite{qin2000determining} to detector blocks, the block reconstruction error is
\begin{equation}
\widehat{\mathbf{f}}_{n,b}^{(k)}
=
\left[
\mathbf{I}_{q}
-
\mathbf{P}_{b,k}\mathbf{P}_{b,k}^{T}
+
\epsilon\mathbf{I}_{q}
\right]^{-1}
\left(
\mathbf{x}_{n,b}
-
\mathbf{P}_{b,k}\mathbf{z}_n^{(k)}
\right)
\label{eq:supp_block_reconstruction}
\end{equation}
where $\mathbf{I}_q$ is the $q\times q$ identity matrix and $\epsilon=10^{-8}$ is a small ridge term used for numerical stability. We evaluate three detector-block scales,
\begin{equation}
s\in\{1,3,5\}
\end{equation}

\paragraph{Diffraction-information weighting}
EBSPs contain Kikuchi-band structure superimposed on slowly varying background intensity \cite{winkelmann2007many}. For an EBSP $\mathbf{x}$, we first form a difference-of-Gaussians band-pass response using detector-space scales
\begin{equation}
\sigma_f=1,
\qquad
\sigma_c=6
\end{equation}
pixels. The filtered pattern is centered and normalized by its root-mean-square magnitude, giving the band-pass normalized pattern $\mathbf{g}(\mathbf{x})$.

Let $\mathcal{N}$ denote horizontally and vertically adjacent pattern pairs drawn from the PCA-fitting set $\mathcal{T}$. The unnormalized information weight at retained detector pixel $j$ is defined as
\begin{equation}
\widetilde{w}_j
=
\left[
\operatorname{Cov}_{(\mathbf{x},\mathbf{x}')\in\mathcal{N}}
\left(
g_j(\mathbf{x}),
g_j(\mathbf{x}')
\right)
\right]_+
\label{eq:supp_raw_weight}
\end{equation}
where
\begin{equation}
[a]_+=\max(a,0)
\end{equation}
The weights are normalized to unit mean,
\begin{equation}
w_j
=
\frac{
\widetilde{w}_j
}{
\displaystyle
\frac{1}{d}
\sum_{\ell=1}^{d}\widetilde{w}_{\ell}
}
\label{eq:supp_weight}
\end{equation}
Thus, larger weights are assigned to detector locations whose band-pass responses vary reproducibly between neighboring scan positions. Candidate detector blocks are sampled in proportion to their mean information weight.

\paragraph{Cross-validated VRE}
Let $\mathcal{B}_s$ denote the sampled detector blocks at scale $s$, and let $w_{b,\ell}$ denote the information weight of pixel $\ell$ in block $b$. The normalized cross-validated VRE (CV-VRE) is
\begin{equation}
\operatorname{CV\text{-}VRE}_{s}(R)
=
\frac{
\displaystyle
\sum_{b\in\mathcal{B}_{s}}
\sum_{\ell=1}^{s^2}
w_{b,\ell}
\operatorname{Var}_{n\in\mathcal{H}}
\left[
\widehat{f}_{n,b,\ell}^{(R-1)}
\right]
}{
\displaystyle
\sum_{b\in\mathcal{B}_{s}}
\sum_{\ell=1}^{s^2}
w_{b,\ell}
\operatorname{Var}_{n\in\mathcal{H}}
\left[
x_{n,b,\ell}
\right]
}
\label{eq:supp_cvvre}
\end{equation}
Here, $\widehat{f}_{n,b,\ell}^{(R-1)}$ is the reconstruction error of detector pixel $\ell$ in block $b$, and $x_{n,b,\ell}$ is its measured centered intensity. The variance is evaluated only over held-out scan positions $\mathcal{H}$.

The three detector scales are combined using their geometric mean,
\begin{equation}
\mathcal{J}(R)
=
\left[
\prod_{s\in\{1,3,5\}}
\operatorname{CV\text{-}VRE}_{s}(R)
\right]^{1/3}
\label{eq:supp_joint_vre}
\end{equation}
The resulting joint CV-VRE, $\mathcal{J}(R)$, is the reconstruction criterion used for rank determination.

\subsection{Marginal-knee rank determination}
\label{app:knee}

The absolute reconstruction minimum is defined as
\begin{equation}
R_{\mathrm{abs}}
=
\operatorname*{arg\,min}_{R}
\mathcal{J}(R)
\label{eq:supp_rabs}
\end{equation}
Because this minimum may lie within a broad plateau, $R_{\mathrm{abs}}$ is used as the upper end of the knee-search interval rather than selected directly.

Let $R_{\mathrm{lowest}}$ denote the smallest candidate rank considered. For
\begin{equation}
R_{\mathrm{lowest}}
\leq
R
\leq
R_{\mathrm{abs}}
\end{equation}
rank and joint CV-VRE are normalized as
\begin{equation}
x(R)
=
\frac{
\ln R-\ln R_{\mathrm{lowest}}
}{
\ln R_{\mathrm{abs}}-\ln R_{\mathrm{lowest}}
};
\qquad
y(R)
=
\frac{
\mathcal{J}(R)-\mathcal{J}_{\min}
}{
\mathcal{J}_{\max}-\mathcal{J}_{\min}
}
\label{eq:supp_knee_normalization}
\end{equation}
where $\mathcal{J}_{\min}$ and $\mathcal{J}_{\max}$ are the minimum and maximum values of $\mathcal{J}(R)$ within the knee-search interval.

Polynomial models
\begin{equation}
p_d(x)=\sum_{m=0}^{d}c_mx^m;
\qquad d\in\{3,4,5,6\}
\end{equation}
are fitted to the normalized reconstruction curve. The polynomial degree is selected using the Bayesian information criterion (BIC). For degree $d$,
\begin{equation}
\mathrm{BIC}_d
=
K\ln\left(\frac{\mathrm{RSS}_d}{K}\right)
+
(d+1)\ln K
\end{equation}
where $K$ is the number of evaluated ranks and $\mathrm{RSS}_d$ is the residual sum of squares of the degree-$d$ fit,
\begin{equation}
\mathrm{RSS}_d
=
\sum_R
\left[
y(R)-p_d(x(R))
\right]^2
\end{equation}
The selected polynomial degree is
\begin{equation}
d^\star
=
\operatorname*{arg\,min}_{d}
\mathrm{BIC}_d
\end{equation}

For
\begin{equation}
p(x)=p_{d^\star}(x)
\end{equation}
the curvature of the fitted normalized reconstruction curve is
\begin{equation}
\kappa(x)
=
\frac{
p''(x)
}{
\left[
1+p'(x)^2
\right]^{3/2}
}
\label{eq:supp_curvature}
\end{equation}
The marginal knee is defined as the maximum positive curvature on the decreasing branch,
\begin{equation}
x^\star
=
\operatorname*{arg\,max}_{
x:\,
p'(x)<0,\,
p''(x)>0
}
\kappa(x)
\label{eq:supp_knee}
\end{equation}

The normalized knee coordinate is mapped back to tensor rank as
\begin{equation}
R^\star
=
\operatorname{round}
\left\{
\exp
\left[
\ln R_{\mathrm{lowest}}
+
x^\star
\left(
\ln R_{\mathrm{abs}}
-
\ln R_{\mathrm{lowest}}
\right)
\right]
\right\}
\label{eq:supp_optimal_rank}
\end{equation}
Thus, $R^\star$ identifies the smallest rank near the onset of reconstruction saturation rather than the absolute minimum of $\mathcal{J}(R)$.

If no decreasing convex portion is found, the implementation selects the maximum absolute curvature on the decreasing portion of the fitted curve. If no decreasing portion is present, $R_{\mathrm{abs}}$ is retained.

\subsection{P-watershed segmentation}

For boundary segmentation, we consider the diffraction-gradient field, $S(x,y)$, obtained by differentiating the coefficient field, $\mathbf{A}(x,y)$ \cite{huang2026neural}:

\begin{equation}
S(x,y)
=
\left[
\sum_{r=1}^{R}
\left(
\frac{\partial A_r}{\partial x}
\right)^2
+
\left(
\frac{\partial A_r}{\partial y}
\right)^2
\right]^{1/2}
\label{eq:smap}
\end{equation}

Before watershed segmentation, the diffraction-gradient field is normalized using percentile-based scaling and clipping, followed by Gaussian smoothing to suppress small-scale fluctuations:

\begin{equation}
T(x,y)
=
\left[
G_{\sigma} *
\operatorname{clip}
\left(
\frac{S-P_1}{P_{99.5}-P_1},
0,1
\right)
\right](x,y)
\label{eq:watershed_topography}
\end{equation}

where $P_1$ and $P_{99.5}$ denote the 1st and 99.5th percentiles of $S$ over the scan domain, respectively, and $G_{\sigma}$ is a Gaussian kernel. In this study, we use $\sigma=0.74$ pixels. The resulting topography is quantized to integer levels for watershed segmentation.

\paragraph{Hierarchical P-watershed}
Regional minima of the topography are used as markers for the initial valued watershed. The resulting contours are subsequently simplified through the P hierarchy \cite{PAlgorithm}. For an initial contour $C$ with altitude $a_0(C)$ and hierarchical-image altitude $h_{i+1}(C)$ at level $i+1$, the generalized P reintroduction criterion is \cite{PAlgorithm}
\begin{equation}
\lambda a_0(C)>h_{i+1}(C)
\label{eq:pcriterion}
\end{equation}
where $\lambda$ is a tunable parameter. In this study, we adopted $\lambda=7.6$ by tuning to the reported subgrain size \cite{bennett2024dynamic} as a reference (Section~\ref{sec:segmentation}).

This allows structurally significant contours that disappear during an intermediate watershed level to re-enter later levels, reducing the premature removal of boundaries that can occur in a standard waterfall hierarchy.

Contours removed at one level of the P hierarchy may reappear at a later level. We therefore retain contour support across the full hierarchy. Let $s_i$ denote the valued segmentation at level $i$, $i=1,\ldots,L_P$. The final boundary is
\begin{equation}
\mathcal{B}_{P}
=
\bigcap_{i=1}^{L_P}
\operatorname{supp}(s_i)
\label{eq:stable_p_boundary}
\end{equation}
Equation~\eqref{eq:stable_p_boundary} retains boundaries that remain embedded throughout the complete hierarchy and provides a stable final partition of the diffraction-gradient field. Connected components of $\Omega\setminus\mathcal{B}_{P}$ define the segmented regions. Boundary pixels are then assigned to the nearest region to obtain a complete segmentation map.

\subsection{Grain and subgrain size analysis}

For each segmented region $j$, the physical area is computed as $A_j=n_j\Delta x\Delta y$, where $n_j$ is the number of scan pixels in the region. Regions that intersect the scan border are truncated and were excluded from the size calculation, so that, as in the reference analysis \cite{bennett2024dynamic}, only complete subgrains contribute to the mean area. We then compute the mean area $\overline{A}$ and report the average lineal-intercept subgrain size using ASTM E112-13 relationship \cite{astm-e112}:

\begin{equation}
\ell
=
\left(
\frac{\pi\overline{A}}{4}
\right)^{1/2}
\label{eq:subgrain_size}
\end{equation}

\section*{Data  and code availability}

EBSD data used in this study are publicly available \cite{bennett_iv_2024_11403783}; code will be released upon publication. 

\section*{Acknowledgments}

This material is based upon work supported by the National Science Foundation Graduate Research Fellowship Program under Grant No.\ DGE-2137419. Any opinions, findings, and conclusions or recommendations expressed in this material are those of the authors and do not necessarily reflect the views of the National Science Foundation.

\bibliography{refs}

\end{document}